\documentclass[a4paper,12pt, leqno]{article}

\usepackage{natbib,enumerate,graphicx,array,mathtools,xcolor}
\usepackage{amsmath}
\usepackage{amsthm}
\usepackage{amssymb}
\usepackage{hyperref}
\usepackage{amsfonts}
\usepackage{amscd}
\usepackage[utf8]{inputenc}
\usepackage{palatino}
\usepackage{centernot}
\usepackage{mathrsfs} 

\newtheorem{theorem}{Theorem}

\newtheorem{corollary}[theorem]{Corollary}

\newtheorem{definition}[theorem]{Definition}

\newtheorem{lemma}[theorem]{Lemma}

\newtheorem{proposition}[theorem]{Proposition}
\theoremstyle{definition}

\theoremstyle{remark}
\newtheorem{example}[theorem]{Example}
\newtheorem{remark}[theorem]{Remark}

\newcommand*  \dd {\mathop{\ \rm d}\nolimits}

\newcolumntype{x}[1]{>{\centering\arraybackslash}p{#1}}
\newcolumntype{C}[1]{>{\centering\let\newline\\\arraybackslash\hspace{0pt}}m{#1}}
\usepackage{setspace}

\def\one{\boldsymbol{1}}

\newcommand* \ad {\mathop{\rm ad}\nolimits }
\newcommand* \ba {\mathop{\rm ba}\nolimits }
\newcommand* \ca {\mathop{\rm ca}\nolimits }
\newcommand* \da {\mathop{\rm da}\nolimits }

\newcommand* \core {\mathop{\rm core}\nolimits }

\newcommand* \Topo {{\scalebox{0.7}{$\mathscr{T}$}}} 
\newcommand* \topo {{\scalebox{0.5}{$\mathscr{T}$}}} 

\def\R{\mathbb{R}}
\def\N{\mathbb{N}}
\def\A{\mathcal{A}}

\def\O{\Omega}
\def\o{\omega}

\def\:={\mathrel{\mathop:}=}

\title{Characterizing Core Nonemptiness through Asymptotic Balancedness in TU-Games \\ with Infinitely Many Players
\thanks{Pintér acknowledges support from the Hungarian Scientific Research Fund under project K 146649 and by the HUN-REN under the project TKCS-2024/34.}}

\author{Bernard Cornet\thanks{Corresponding author: Department of Economics, The University of Kansas, 1460 Jayhawk Boulevard, Lawrence 66045, KS, USA, cornet@ku.edu}, and Mikl\'os Pint\'er\thanks{Corvinus University of Budapest and HUN-REN-BME-BCE Quantum Technology Research Group, pmiklos@protonmail.com.}}

\begin{document}
	
\maketitle

\begin{abstract}

This paper studies balancedness, asymptotic balancedness, and core nonemptiness in transferable utility games with infinitely many players, including games with restricted cooperation. We extend the standard notion of balancedness and introduce asymptotic balancedness using the closure of the convex cone generated by pairs consisting of a coalition's indicator function and its value, together with the negative of the grand-coalition pair. We examine how this condition depends on the topology on the space $S$ of simple measurable functions.

Our main theorem shows that, for any allocation space $T$ of addi\-tive real-valued set functions, there are suitable locally convex topologies $\Topo$ on $S$ for which  the corresponding $\Topo$-asymptotic balancedness conditions are equivalent to nonemptiness of the $T$-core. By choosing the topology appropriately, we recover known characterizations and obtain new ones for the nonemptiness of the additive, bounded additive, countably additive, $\kappa$-additive, and Dirac cores. We also establish conditions under which standard balancedness characterizes core nonemptiness  in  games with infinitely many players and   unrestricted cooperation.
		
\end{abstract}

\section{Introduction}

The core is one of the central solution concepts in cooperative game theory \citep{Shapley1955,Gillies1959}. In a transferable utility (TU) game, it consists of allocations that are efficient and coalitionally rational: no feasible coalition can obtain more than the total amount allocated to its members. For games with finitely many players, the Bondareva--Shapley Theorem \citep{Bondareva1963,Shapley1967} characterizes core nonemptiness: the core is nonempty if and only if the game is balanced. This result also holds under restricted cooperation \citep{Faigle1989}, where only a specified class of coalitions is feasible, provided balancedness is defined with respect to that class.

For games with infinitely many players, characterizing core nonemptiness requires further care. In particular, the conclusion can depend on the class of additive set functions used to represent allocations. Bounded additive \citep{Schmeidler1967,MarinacciMontrucchio2004,BartlPinter2023,CornetPinter2026}, bounded countably additive \citep{Kannai1969,Schmeidler1967,BartlPinter2024}, and bounded $\kappa$-additive \citep{BartlPinter2024} set functions may define different cores. In this paper, we also consider the $\ad$-core, whose allocations are arbitrary additive set functions, and the $\da$-core, whose allocations are finite linear combinations of   Dirac set functions.

We develop a \emph{common framework} for these core notions that is general enough to cover all of them without being unnecessarily general. They share the same efficiency and coalitional rationality constraints and differ only in the choice of allocation space. We extend the usual finite-player notion of balancedness to arbitrary player sets and formulate asymptotic balancedness relative to a locally convex topology $\Topo$ on the space $S$ of simple measurable functions. Both notions are formulated  through convex cones generated by coalition indicators and coalition values. 

Our main theorem shows that, for any allocation space $T$ and any locally convex topology $\Topo$ satisfying $\sigma(S,T) \subseteq \Topo \subseteq \tau(S,T)$, that is, lying between the weak and Mackey topologies of the dual pair $\langle S, T\rangle$, \emph{the $T$-core is nonempty if and only if the game is $\Topo$-asymptotically balanced}.
Thus the allocation space $T$ determines the relevant compatible topologies, and weaker topologies correspond to smaller allocation spaces and hence smaller cores.  Topologies with the same continuous dual yield equivalent asymptotic balancedness conditions. The proof relies on two classical tools: a version of the theorem of \citet{KyFan1968} on infinite systems of linear inequalities, which characterizes the nonemptiness of the core for a given topology $\Topo$, and the Mackey--Arens theorem, which identifies the topologies compatible with a given allocation space $T$. We use both without assuming that the topology is Hausdorff. This allows us to choose an arbitrary allocation space, including one that does not separate the points of $S$, and to treat Hausdorff and non-Hausdorff topologies within a unified
framework.

We also determine when standard balancedness and asymptotic balancedness coincide. If the class of feasible coalitions $\A'$ is finite and $\Topo$
is Hausdorff, balancedness and $\Topo$-asymptotic balancedness
coincide. With infinitely many feasible coalitions, they need not coincide. For games without restricted cooperation, balancedness characterizes nonemptiness of the $\ad$-core without any boundedness assumption. If such a game is bounded below, its $\ad$-core and $\ba$-core coincide, so balancedness also characterizes nonemptiness of the $\ba$-core and is equivalent to asymptotic balancedness for the sup-norm topology. By contrast, under restricted cooperation, a bounded and balanced   game may have an empty $\ba$-core.  A related approach based on mathematical finance is developed in \citet{Cornet2025,CornetPinter2026}.

The paper is organized as follows. Subsections \ref{sec:subsec21}--\ref{sec:subsec23} introduce the game-theoretic setting and the notions of core, balancedness, and asymptotic balancedness. Subsections \ref{sec:subsec24}--\ref{sec:subsec25} present and prove the main theorem.
Subsection \ref{sec:subsec26} applies the framework to the different  allocation spaces and their respective cores. Subsections \ref{sec:subsec27} and \ref{sec:subsec28} study games without restricted cooperation and use balancedness to characterize non\-emptiness of the additive and bounded additive cores. The final section concludes.

\section{Core nonemptiness and asymptotic balancedness}\label{sec:sec2}

\subsection{Games and core}\label{sec:subsec21}
 
 \subsubsection{Games and feasible coalitions} 
We first introduce some notation and basic concepts. Let $\Omega$ be a nonempty set and let $\A' \subseteq  2^\Omega$. In the language of cooperative game theory, $\Omega$ is the set of players and $\A'$ is a collection of feasible coalitions. We assume that the grand coalition $\Omega$ and the empty coalition are feasible, that is,  $\Omega \in \A'$ and $\emptyset \in \A'$. A transferable-utility  game (henceforth, simply a \emph{game}) is a set function $v \colon \A' \to \R$ satisfying $v(\emptyset) = 0$. We denote by $\mathcal{G}(\Omega, \A')$ the class of games with player set $\Omega$ and class of feasible coalitions~$\A'$.  

A field $\A \subseteq 2^\Omega$ is a collection of subsets of $\Omega$  that contains $\emptyset$ and  is closed under complements and finite unions. We say that $v \in \mathcal{G}{(\Omega, \A')}$ is a game without restricted cooperation if $\A'$ is a field and that $v$ is a game with restricted cooperation if $\A'$ is not a field. In either case, we denote by $\A$ the field generated by $\A'$, that is, the smallest field of
subsets of $\Omega$ containing $\A'$. For $A \in \A$, we denote by $\one_A \colon \Omega\to\{0,1\}$ its indicator function, defined by $\one_A(\omega)=1$ if $\omega\in A$ and $\one_A(\omega)=0$ otherwise, with the convention $\one_\emptyset = 0$.

\subsubsection{Allocation spaces and the core}

The core is a central solution concept in cooperative game theory. It was introduced by \citep{Shapley1955,Gillies1959} in the finite-player setting, where the {\it allocation space} is naturally specified. When $\Omega$ is infinite, several notions of the core have been considered, depending on the choice of the allocation space $T$. Given the space $T$, the core of $v$ relative to $T$ is the set of $\mu \in T$ satisfying the {\it efficiency} constraint $\mu(\Omega) = v(\Omega)$ and the {\it coalitional rationality} constraints $\mu(A) \geq v(A)$ for every $A \in \A'$. Thus, no feasible coalition can obtain more under $v$ than the amount assigned to it by $\mu$.
 
In all the core notions we consider the efficiency constraint and the coalitional constraints remain unchanged. The allocation space, that is, the ambient space in which the core allocation lives,  may  be any subspace of $\ad:=\ad(\Omega,\A)$, the vector space of additive real-valued set functions on $(\Omega,\A)$, that is, $\mu \colon \A \to \R$ such that $\mu (A \cup B) = \mu(A) +\mu ( B)$ for all  disjoint $A, B \in \A$. Let $\ba:=\ba(\Omega,\A)$ denote the vector space of bounded additive set functions over $(\Omega,\A)$, where bounded means that  for some $M > 0$, $| \mu(A) | \leq M$  for all $A \in \A$. Moreover, let $\ca:=\ca(\Omega,\A)$ denote the vector space of bounded countably additive set functions over $(\Omega,\A)$. Countably additive means that, for every sequence of pairwise disjoint sets $(A_k)_{k \geq 1}$ in $\A$ whose union belongs to $\A$, $\mu (\cup_{k=1}^\infty A_k) = \sum_{k=1}^\infty \mu(A_k)$. We also consider the vector spaces of $\kappa$-additive set functions, denoted by $\ba^\kappa:=\ba^\kappa(\Omega,\A)$, where $\kappa$ is an infinite cardinal; see below for the definition. Finally, let $\da:=\da (\Omega,\A)$ denote the vector space spanned by the Dirac set functions $\delta_\omega$, $\omega\in \Omega$, defined by  $\delta_\omega(A):=\one_A(\omega)$ for $A\in \A$. From Lemma \ref{kappa} below we have: 
\begin{equation}\label{eq:eq1}
\da \subseteq\cdots\subseteq \ba^{\kappa^+} \subseteq\ba^\kappa \subseteq \cdots \subseteq \ba^{\aleph_1} = \ca \subseteq \ba^{\aleph_0} = \ba \subseteq \ad.
\end{equation}
When $\Omega$ is finite, $\da  = \ad$, so all considered cases coincide. When $\Omega$ is infinite, the inclusions in \eqref{eq:eq1}  may be strict. These allocation spaces therefore give rise to different notions of the core, while the efficiency and coalitional rationality constraints remain unchanged.

\begin{definition}\label{def:def1} 
We call any vector subspace $T$ of $\ad$ an allocation space. For $v\in\mathcal G(\Omega,\mathcal A')$ and an allocation space $T$, define
\begin{equation*}
T\text{-}\core(v)   = \bigl\{ \mu \in  T \colon \mu(A) \geq v(A) \text{ for all } A \in \A', \ \mu(\Omega) = v(\Omega)\bigr\} .
\end{equation*}
Then for each choice of the  allocation space:
\begin{equation*}
T = \da,    \hdots,    \ba^{\kappa^+}, \ba^\kappa,    \hdots,   \ba^{\aleph_1}   = \ca,   \ba^{\aleph_0} = \ba, \text{ and } \ad   , 
\end{equation*}
\noindent we can associate the corresponding core notions: 
\begin{equation*}
\da\text{-}\core(v), \hdots, \ba^\kappa\text{-}\core(v), \hdots,\ca\text{-}\core(v), \ba\text{-}\core(v), \ad\text{-}\core(v)   .
\end{equation*}
\end{definition}
For finite player sets and games without restricted cooperation, the classical Bondareva-Shapley theorem \citep{Bondareva1963,Shapley1967} \break characterizes the nonemptiness of the core by the balancedness of the ga\-me. See also \citet{Faigle1989} for related results on games with restricted cooperation. This characterization does not extend directly to games with infinitely many players. Following \citet{Schmeidler1967}, this paper characterizes the nonemptiness of the $T$-$\core(v)$  for an arbitrary linear subspace  $T$ of $\ad$. This will allow us to recover directly the results proved for the $\ba$-$\core(v)$, $\ca$-$\core(v)$, and $\ba^\kappa$-$\core$   by \citet{Schmeidler1967,Kannai1969,Kannai1992,MarinacciMontrucchio2004,BartlPinter2023,BartlPinter2024}.

\subsection{Balancedness }\label{sec:subsec22}

\subsubsection{Definition}
We now introduce the notion of balancedness of a game $v$. The following definition extends the standard notion of balancedness for games with finitely many players to the case of an arbitrary player set $\Omega$. We write $\mathbb{N}^\ast$ for the set of strictly positive integers and we let $S:=S(\Omega, \A) $ be the space of simple $\A$-measurable real-valued functions $x \colon \Omega \to \R$.
 
\begin{definition}\label{def:balanced}  
The  game $v \in \mathcal{G}{(\Omega,\A')}$ is balanced if 
for all $K \in \N^\ast,   (\theta_k) \in \R^K_+,  (A_k)\in (\A')^K$, one has
\begin{equation*} \tag{BA}
 \sum_{k=1}^K \theta_k \one_{A_k}=\one_\Omega  \implies   \sum_{k=1}^K \theta_k v({A_k})\le v(\Omega)     .
\end{equation*}
\noindent Equivalently, $v$ is balanced  if 
\begin{equation*}
 \forall z\in \R,\  \big[ (\one_\Omega,z) \in   Q_{ v} \implies z \leq v(\Omega)\big]   ,
\end{equation*}
\noindent where  $Q_v$ is the convex cone in $S \times \R$ generated by $(0,0)$ and the points $\big(\one_A, v(A)\big)$ for $A\in \A'$, that is, 
\begin{equation*}
Q_v:=\Big\{ \Big( \sum_{k=1}^K \theta_k \one_{A_k}  ,\, \sum_{k=1}^K \theta_k v({A_k}) \Big) \colon K\in \N^\ast, \, (\theta_k) \in \R^K_+, (A_k)\in (\A')^K \Big\}   .
\end{equation*}
\end{definition}

\subsubsection{Equivalent definition of balancedness}
The following lemma provides a characterization of balancedness in terms of a different cone that will be   used to define asymptotic balancedness. For $v \in \mathcal{G}(\O,\A')$, we consider the convex cone $C_v \subseteq S \times \R$ generated by \break $(0,0)$, $-\big(\one_\Omega, v(\Omega)\big)$, and $\big(\one_A, v(A)\big)$ for $A\in \A'$, that is
\begin{multline}
C_v := \Big\{ \Big( \theta_0(-\one_\Omega)+\sum_{k=1}^K \theta_k \one_{A_k}\, ,\, \theta_0 (-v(\Omega)) + \sum_{k=1}^K \theta_k v({A_k}) \Big) \colon \\ 
K \in \N^\ast, \theta_0 \in \R_+,\, (\theta_k) \in \R^K_+, (A_k) \in (\A')^K \Big\},
\end{multline}
\noindent and we note that  $C_v = Q_v - \R_+(\one_\Omega,v(\Omega))$.

\begin{lemma}\label{lemma1}
Take a game $v \in \mathcal{G}(\O,\A')$. Then
\begin{description}
\item[(a)]  $Q_v \subseteq C_v$. 

\item[(b)] The following  assertions are equivalent:
\begin{enumerate}
\item \ $v$ is balanced; 

\item $\forall y\in \R, \ [(0,y) \in C_{ v} \implies y \leq 0]$.
\footnote{This is also equivalent to  (3): \ $C_v \cap (\{0\}\times\R_+) = \{(0,0)\}$, or to (4):\ $(0,1)\not \in C_v$.}
\end{enumerate}
\end{description}
\end{lemma}

\begin{proof}
\textbf{(a)}: Take $\theta_0 = 0$. 

\noindent 
\textbf{(b)}:  $\emph{1}. \implies \emph{2}.$: Let $y \in \R$ be such that $(0,y)\in C_v$. Then there exist $K \in \N^\ast$, $(\theta_0,\theta_1,\dots,\theta_K) \in \R^{K+1}_+$, and $(A_1,\dots,A_K)\in (\A')^K$ such that 
\begin{equation*}
0 = \theta_{0}(-\one_\Omega) + \sum_{k=1}^K \theta_k \one_{A_k} \ \text{ and } \ y = \theta_{0}( - v(\Omega)) + \sum_{k=1}^K \theta_k v(A_k).
\end{equation*}
If  $\theta_{0} > 0$,  we get $(\one_\Omega, y/\theta_{0} + v(\Omega)) \in Q_v$. Applying balancedness, we get $y / \theta_{0} + v(\Omega) \leq v(\Omega)$ and hence $y \leq 0$. 

If $\theta_{0} = 0$, then $\sum_{k=1}^K \theta_k \one_{A_k} = 0$, hence $\theta_k \one_{A_k} = 0$ for all $k$. Then every $A_k$ with $\theta_k > 0$ must be empty. Since $v(\emptyset) = 0$, we get $\theta_k v(A_k) = 0$ for all $k$. Therefore $y = \sum_{k=1}^K \theta_k v(A_k) = 0$. 
 
$\emph{2}. \implies \emph{1}.$: Let $z \in \R$ be  such that $(\one_\Omega, z)\in Q_v$. Then there exist $K \in \N^\ast$, $(\theta_1,\dots,\theta_K) \in \R^{K}_+$, and $(A_1,\dots,A_K)\in (\A')^K$ such that  $\one_\Omega = \sum_{k=1}^K \theta_k \one_{A_k} $, and   $z = \sum_{k=1}^K \theta_k v(A_k) $. Thus
\begin{equation*}
(0,y) = \big(- \one_\Omega + \sum_{k=1}^K \theta_k \one_{A_k}, -v(\Omega) + z\big) \in C_v  .
\end{equation*}
From \emph{2}, we get $y = - v(\Omega) + z \leq 0$, hence $z \leq v(\Omega)$.
\end{proof}

In the definition of $C_v$, the coefficient $\theta_0$ is constrained to be nonnegative. The following remark shows that allowing $\theta_0$ to range over $\R$ leaves $C_v$ unchanged, because $(\one_\Omega,v(\Omega)) \in C_v$.

\begin{remark}\label{C_v=C'_v} 
Take a game $v \in \mathcal{G}{(\O,\A')}$. Then $C_v = C'_v$, where  
\begin{multline}
C'_v = \Big\{ \Big(\theta_0\one_\Omega + \sum_{k=1}^K \theta_k \one_{A_k}, \, \theta_0 v(\Omega) + \sum_{k=1}^K \theta_k v({A_k}) \Big) \colon \\
K \in \N^\ast, \, \theta_0 \in  \R,\, (\theta_k) \in \R^K_+,\, (A_k) \in (\A')^K \Big\}.
\end{multline}
\end{remark}

\subsection{Asymptotic balancedness}\label{sec:subsec23}

\subsubsection{Definition}

We strengthen the notion of balancedness by replacing the convex cone $C_v$ in Lemma \ref{lemma1} with its closure. Throughout this subsection, $S:=S(\Omega,\A)$ is  endowed with a vector space topology $\Topo$ and $\overline{C_v}^\topo$ denotes the closure of $C_v$ in $S\times\R$ for the product topology $\Topo\times\Topo_\R$, where $\Topo_\R$ is the Euclidean
topology on $\R$.

\begin{definition} \label{def:asymp-balanced}   
Let  $v \in \mathcal{G}{(\Omega,\A')}$, and let  $S$ be endowed with a vector space topology $\Topo$. The game $v$ is $\Topo$-asymptotically balanced if
\begin{equation*}\tag{$\Topo\text{-ABA}$}  \forall y\in \R,\ [(0,y) \in \overline{C_{v}}^\topo   \implies  y \leq 0]  ,\\
 \footnote{This is also equivalent to: \ $\overline{C_{v}}^\topo \cap (\{0\}\times\R_+) = \{(0,0)\}$, or to:\ $(0,1)\not \in \overline{C_{v}}^\topo$.}
\end{equation*}
\end{definition}
  
Lemma \ref{lemma1} shows that balancedness can be characterized using either $Q_v$ or $C_v$. The following lemma shows that the corresponding characterizations cease to be equivalent when these convex
cones are replaced by their closures.

 \begin{lemma} \label{OtherABA} 
Under the assumptions of Definition \ref{def:asymp-balanced}, consider the conditions:

\par\bigskip
\noindent
\begin{tabular*}{\linewidth}
{@{}l@{\extracolsep{\fill}}c r@{}}
$(\Topo\text{-ABA'}):$
&
$\displaystyle
\forall z\in\R,\ 
[(\one_\Omega,z)\in\overline{C_v}^\Topo
\implies z\leq v(\Omega)],
$
&
$\phantom{(\Topo\text{-ABA''}):}$
\\[1ex]
$(\Topo\text{-ABA''}):$
&
$\displaystyle
\forall z\in\R,\ 
[(\one_\Omega,z)\in\overline{Q_v}^\Topo
\implies z\leq v(\Omega)].
$
&
$\phantom{(\Topo\text{-ABA''}):}$
\end{tabular*}
\par\bigskip

\noindent Then one has
\begin{equation*}
 (\Topo\text{-ABA}) \Longleftrightarrow (\Topo\text{-ABA'}) \Longrightarrow ( \Topo\text{-ABA''}) \Longrightarrow \text{(BA)}, 
\end{equation*}
\noindent and the two implications are strict in general. 
\end{lemma}

 \begin{proof}
($\Topo$-ABA) $\Longleftrightarrow$ ($\Topo$-ABA'): Assume ($\Topo$-ABA) holds. Let $z \in \R$ such that $(\one_\Omega,z)\in  \overline{C_{ v}}^\topo$. Since $(-\one_\Omega,-v(\Omega))\in C_v\subseteq \overline{C_v}^\topo $ and
$\overline{C_v}^\topo$ is a convex cone,
\begin{equation*}
(0,z - v(\Omega)) = (\one_\Omega,z) + (-\one_\Omega,-v(\Omega)) \in \overline{C_v}^\Topo.
\end{equation*}
Therefore, by ($\Topo$-ABA) one gets $z - v(\Omega) \leq 0$. Thus ($\Topo$-ABA') holds.

Conversely, assume ($\Topo$-ABA')  holds. Let $y \in \R$ such that $(0,y) \in \overline{C_{ v}}^\topo$. Since $(\one_\Omega,v(\Omega))\in C_v\subseteq \overline{C_v}^\Topo$, which is a convex cone one gets
\begin{equation*}
(\one_\Omega,y + v(\Omega)) = (0,y)+(\one_\Omega,v(\Omega)) \in \overline{C_v}^\Topo   .
\end{equation*}
By ($\Topo$-ABA$'$), $y + v(\Omega)\leq v(\Omega)$. Thus $y\leq0$. Hence   ($\Topo$-ABA) holds.

($\Topo$-ABA') $\implies$ ($\Topo$-ABA''): Since $Q_v\subseteq C_v$, we have $\overline{Q_v}^\topo\subseteq\overline{C_v}^\topo$. The implication follows.

($\Topo$-ABA') $\centernot \Longleftarrow$ ($\Topo$-ABA''):   See \citet[Example 27 and Remark 28]{BartlPinter2024}.

($\Topo$-ABA'') $\implies$ (BA): It is because $Q_v \subseteq \overline{Q_v}^\topo$.

($\Topo$-ABA'') $\centernot \Longleftarrow$ (BA):  Let $\Omega = \mathbb{N^\ast}$, and take the finite-cofinite field \break $\mathcal{A} = \bigl\{A \subseteq \Omega \colon A \text{ is finite or } A^\complement \text{ is finite}\bigr\}$. Define the game $v \colon \mathcal{A} \to \R$ as $v(A) =  |A|$, if $A$ is finite and  $v(A) = -| A^\complement |$, if $A^\complement$ is finite. In particular, $v(\emptyset) = v(\Omega) = 0$. Notice that $v$ is additive, hence it is balanced.

Let $B_n = \{1,\ldots,n\}$, and set $x_n = \one_\Omega + \frac1{n} \one_{B_n}$, $n \in \N^\ast$. Since $v(\Omega) = 0$ and $v(\{n\})=1$, for all $n \in \N^\ast$, we have   
\begin{equation*}
(x_n,1) = (\one_\Omega,v(\Omega)) + \frac1{n} \sum_{k=1}^{n} (\one_{\{k\}},v(\{k\})) \in Q_v   .
\end{equation*}
However, $x_n \to \one_\Omega$ in the sup norm. Therefore, $(\one_\Omega,1) \in \overline{Q_v}^\topo$, that is, even though $v$ meets (BA) it does not ($\Topo_{\|\cdot\|_\infty}$-ABA'').
\end{proof}

Comparing Lemma \ref{OtherABA} with Lemma \ref{lemma1} reveals an important difference between balancedness and asymptotic balancedness. Although balancedness can be characterized using either $Q_v$ or $C_v$, the
corresponding conditions involving their closures are not equivalent in general.

As we shall show in the next section, the condition $(\Topo\text{-ABA})$ characterizes the nonemptiness of the core for the corresponding allocation space. The weaker condition $(\Topo\text{-ABA}'')$ does not provide such a characterization. This explains our choice of $C_v$ in the definition of asymptotic balancedness.

\subsubsection{Properties of asymptotic balancedness}
The following proposition gives several properties of asymptotic balancedness. When the collection of feasible coalitions $\A'$ is finite, the cone $C_v$ is closed for every Hausdorff vector space topology
on $S$, so balancedness and asymptotic balancedness coincide.
If $\Topo_1\subseteq\Topo_2$, then $(\Topo_1\text{-ABA})$ implies $(\Topo_2\text{-ABA})$. Finally, two locally convex topologies on $S$ with the same continuous dual yield equivalent
conditions of asymptotic balancedness.

\begin{proposition} \label{prop:variousABA} 
Let $v \in \mathcal{G}{(\Omega,\A')}$ be a  game with or without restricted cooperation, and let $S $ be endowed with a vector space topology $\Topo$.  
\begin{enumerate}
\item ($\Topo$-ABA) $\implies$ (BA).

\item If $\A'$ is  finite and $\Topo$ is Hausdorff, then (BA) $\Longleftrightarrow$ ($\Topo$-ABA).
\footnote{This result and the following one may fail if $\Topo$ is not Hausdorff. Let $\Omega=\{1,2\},  \A'=2^\Omega,$ and define
$v(\{1\}) = 1, v(\{2\}) = -1, v(\Omega) = v(\emptyset) = 0$.
The game is additive, hence balanced.
Endow $S$ with the indiscrete topology. This is a vector space topology, and $(\one_{\{1\}},1)\in C_v.$
In the product topology, $(0,1)\in\overline{C_v}^\topo.$ Thus the game is not $\Topo$-asymptotically balanced.}

\item If $\Omega$ is  finite and $\Topo$ is Hausdorff, then (BA) $\Longleftrightarrow$ ($\Topo$-ABA).

\item Let  $\Topo_1$, $\Topo_2$ be vector space topologies on $S $ such that $\Topo_1 \subseteq \Topo_2$. Then
\begin{equation*}
(\Topo_1\text{-ABA}) \implies (\Topo_2\text{-ABA})  .
\end{equation*}
\item Let $\Topo_1$ and $\Topo_2$ be two  locally convex topologies on $S$ with the same continuous dual, that is $(S,\Topo_1)' = (S ,\Topo_2)'$. Then
\begin{equation*}
\big( \Topo_1\text{-ABA} \big) \Longleftrightarrow \big( \Topo_2\text{-ABA} \big)   .
\end{equation*}
\item Let $\sigma (S, S')$ and $\tau (S,S')$ be the weak topology and the Mackey topology on $S $ respectively. Then 
\begin{equation*}
\big( \sigma (S ,S'  )\text{-ABA} \big) \Longleftrightarrow \big(\tau (S ,S')\text{-ABA} \big)   .
\end{equation*}
\end{enumerate}
\end{proposition}

\begin{proof} 
\emph{1}.:  This follows directly from Lemma \ref{OtherABA}.

\emph{2}.: If $\A'$ is finite,  the convex cone $C_v$ is generated by finitely many vectors $- (\one_\Omega, v(\Omega) )$ and $(\one_A, v(A))$ for ${A \in \A'}$. Thus it is  $\Topo$-closed; see, for example \citet[Corollary 5.25]{AliprantisBorder2006}. Hence, $\overline{C_v}^\topo = C_v$, and the balancedness and asymptotic balancedness conditions coincide.

\emph{3}.: If $\Omega$ is finite, then $\A'$ is also finite, and the result follows from Part~\emph{2}.

\emph{4}.: This follows directly from the definition of asymptotic balancedness and the fact that   $\overline{C_v}^{\topo_2} \subseteq \overline{C_v}^{\topo_1}$ whenever $\Topo_1 \subseteq \Topo_2$.

\emph{5}.: This follows from the fact that the two topologies have the same collection of closed convex sets; see for example \citet[IV, Proposition 1, p. 1]{Bourbaki1981}.
 Thus $\overline{C_v}^{\topo_1} = \overline{C_v}^{\topo_2}$ since $C_v$ is a convex cone. Therefore  ($\Topo_1$-ABA) and ($\Topo_2$-ABA) are equivalent. 

\emph{6}.: This follows from Part \emph{5}, since $\sigma (S,S')$ and $\tau (S,S' )$ are locally convex topologies on $S (\Omega,\A)$ with the same continuous dual.
\end{proof}

\subsection{The main characterization}\label{sec:subsec24} 

\subsubsection{The main theorem}

This section characterizes the nonemptiness of the core of a game  in terms of its asymptotic balancedness in a general framework.  Our main theorem contains three parts. In  Part \textbf{(a)},  $S:=S(\Omega,\A)$ is endowed with a locally convex topology $\Topo$, without assuming that $\Topo$  is Hausdorff. We show that $v$ is $\Topo$-asymptotically balanced if and only if its $T$-core is nonempty, where  $T = \ad_\topo (\Omega,\A)$ is the space of additive set functions $\mu $, whose associated integral functional $L_\mu \colon x \mapsto \int_\Omega x \dd \mu$  is $\Topo$-continuous.  

Part \textbf{(b)}  addresses the  following questions. Given an arbitrary  allocation space $T$, can we  choose a locally convex topology $\Topo$ on $S$ such that $\Topo$-asymptotic balancedness of $v$ characterizes  the nonemptiness of  $T$-$\core (v)$? Is this topology unique? 
 The answer to the first question is affirmative. By the
Mackey--Arens theorem, the compatible locally convex topologies $\Topo$ on $S$  are precisely those satisfying $\sigma(S,T)\subseteq\Topo\subseteq\tau(S,T),$ where $\sigma(S,T)$ and $\tau(S,T)$ are the weak and Mackey topologies associated with the pairing between $S$ and $T$.

 The freedom to choose an arbitrary allocation space, including one that does not separate the points of \(S\), allows us to treat Hausdorff and non-Hausdorff topologies within a unified framework.
The topology $\Topo$ can be chosen to be Hausdorff if and
only if $T$ separates the points of $S$.
This condition holds, in particular, whenever $T$ contains
all the Dirac set functions on $\Omega$. 
Such a topology is generally not unique, although it is unique when $T$ is finite-dimensional, in particular when $\Omega$ is finite; see Remark \ref{finite}.

We can now state our main theorem.

\begin{theorem}\label{thm:thm100}
Let $v\in {\cal G}(\Omega, \A')$, where $\A' \subseteq 2^\Omega$ contains $\emptyset$ and $\Omega$. Let  $\A \subseteq 2^\Omega$ be   the field generated by $\A'$, and $S:=S(\Omega, \A).$

\noindent(a) Let $S$ be  endowed with a  
locally convex topology~$\Topo$, and define
\begin{equation*}
\ad_\topo:= \left\{ \mu\in \ad \colon L_\mu \colon x \to \int_\Omega x \dd \mu \text{ is } \Topo \text{-continuous} \right\}.
\end{equation*}
Then the following conditions are equivalent:
\begin{enumerate}
\item  \ $v$ is $ \Topo$-asymptotically balanced;  

\item \ $\emptyset\neq  \ad_\topo$-$\core (v) .$
\end{enumerate}
(b) Let  $T$ be an arbitrary allocation space, and let $\Topo$ be  a  locally convex  topology  on $S$ satisfying
$$\sigma(S,T)\subseteq \Topo\subseteq \tau(S,T)   .$$
Then $T = \ad_\topo$ and the following  conditions  are equivalent:
\begin{enumerate}
\item \qquad ($\Topo$-ABA): \ $v$ is $ \Topo$-asymptotically balanced;  

\item \qquad $\emptyset\neq  T$-$\core (v) := \big\{ \mu \in T \colon \mu(A) \geq v(A), \ \forall A \in \A', \  \mu(\Omega) = v(\Omega)\big\}$. 
\end{enumerate}
\noindent
(c) Assume that $\sigma(S,T)\subseteq \Topo\subseteq \tau(S,T).$ Then 
$$
 \Topo  \text{ Hausdorff } \iff T \text{ separates } S,
 $$ 
which holds in particular if $T$ contains all the Dirac set functions on~$\Omega$.
\end{theorem}

For a given allocation space $T$, asymptotic balancedness is independent of the choice of compatible locally convex topology.

\begin{corollary}
Let $T$ be an allocation space, and let $\Topo_1$ and
$\Topo_2$ be locally convex topologies on $S$ satisfying
$$
\sigma(S,T)\subseteq\Topo_i\subseteq\tau(S,T),
\qquad i=1,2.
$$
Then $v$ is $\Topo_1$-asymptotically balanced
if and only if it is $\Topo_2$-asymptotically balanced.
\end{corollary}

\begin{proof}
By Part~(b) of Theorem~\ref{thm:thm100},
both conditions are equivalent to the nonemptiness
of $T$-$\core(v)$.
\end{proof}

\subsubsection{Consequences and examples}

The following remark shows that the choice of the topology $\Topo$ in  Theorem \ref{thm:thm100}.(b) is unique when $T$ is finite-dimensional, in particular when $\Omega $ is finite.

\begin{remark}\label{finite}
If $T$ is finite-dimensional, then $\sigma(S,T)=\tau(S,T),$ even when $\Omega$ is infinite, since $S$ separates the points of $T$, and the topology $\sigma(T,S)$ coincides with the usual finite-dimensional topology on $T$.

Indeed, let $\mu_1,\dots,\mu_n$ be a basis of $T$.
For every absolutely convex $\sigma(T,S)$-compact set $K\subseteq T$,
there exists $M_K>0$ such that $p_K(x):=\sup_{\mu\in K}|\langle x,\mu\rangle|
\leq M_K\sum_{j=1}^n|\langle x,\mu_j\rangle|.$ Thus every seminorm generating \break $\tau(S,T)$ is
$\sigma(S,T)$-continuous, and the two topologies
coincide.
Consequently, the compatible topology in Part~(b)
of Theorem~\ref{thm:thm100} is unique whenever
$T$ is finite-dimensional, in particular whenever
$\Omega$ is finite.
\end{remark}

We illustrate the importance of allowing non-Hausdorff topologies \break through an
example with two players, in which $T$ is spanned by a single Dirac set
function.

\begin{example}[A single Dirac allocation space]\label{exampledirac1}
Let $\Omega=\{1,2\}$, $\A=2^\Omega$, $S:=S(\Omega,\A)$, and
$T:=\operatorname{span}\{\delta_2\}\subseteq\ad$, where $\delta_2$ is the Dirac
set function for Player~$2$.

Identifying $S$ with $\R^2$ through $x\mapsto (x(1),x(2))$, we have
$\langle x,\delta_2\rangle=x(2)$. The weak topology $\sigma(S,T)$ is therefore
generated by the seminorm $p(x):=|x(2)|$, and its open sets are the sets
$\R\times U$, where $U$ is open in $\R$. It is not Hausdorff, since the nonzero
element $x=(1,0)$ satisfies $\langle x,\mu\rangle=0$ for every $\mu\in T$.
Since $T$ is finite-dimensional, Remark~\ref{finite} gives
$\sigma(S,T)=\tau(S,T)$. Hence, by the Mackey--Arens theorem,
$\Topo:=\sigma(S,T)$ is the unique locally convex topology on $S$ whose
continuous dual is $L(T)$.

Consider now the game $v:2^\Omega\to\R$ defined by $v(\emptyset)=0$,
$v(\{1\})=1$, $v(\{2\})=-1$ and $v(\Omega)=0$. Since $v$ is additive, it
belongs to its own $\ad$-core and is therefore balanced. Its $T$-core is empty:
if $\mu=c\,\delta_2$ is efficient, then $c=0$, so $\mu(\{1\})=0<v(\{1\})$.
In accordance with Theorem~\ref{thm:thm100}, $v$ is not $\Topo$-asymptotically
balanced: $(1_{\{1\}},1)\in C_v$ and $1_{\{1\}}$ cannot be separated from $0$
in $\Topo$, so $(0,1)\in\overline{C_v}^{\,\Topo}$.
\end{example}

\subsection{Proof of the main theorem}\label{sec:subsec25}

\subsubsection{The isomorphism $L:\ad \to S^*$}
We   establish several lemmas before proving the theorem. 
By Lemma \ref{isomorphismL1}, the map $L \colon \mu \longmapsto L_\mu$ is a linear isomorphism  from $\ad:=\ad(\Omega,\A)$ onto the   algebraic dual $ S^\ast$ of $S$. Moreover, its restriction maps $\ad_\topo$ onto $(S,\Topo)'$, that is, $(S,\Topo)'=L(\ad_\Topo)$, the image of $T=\ad_\Topo$ by $L$. Thus, $L$ canonically identifies  the allocation space $\ad_\topo$ associated with $\Topo$, with the continuous dual $(S,\Topo)'$.  We write $T \simeq_L(S, \Topo)'$ for this identification. 

\begin{lemma} \label{isomorphismL1}
 For $\mu\in \ad$ and  $x \in S,$ with finitely many distinct values $x_1,\dots,x_K,$ with $  A_k:= \{\omega \in \Omega \colon x(\omega) = x_k\} \in \A $ for all $k,$ define 
\begin{equation*}
L_\mu( x) := \int_\Omega x \dd \mu :=\sum_{k=1}^K x_k \,\mu (A_k).
\end{equation*}
\begin{enumerate}
\item  
The mapping $(x,\mu)\mapsto  \int_\Omega x \dd \mu,$ from
$S\times\ad$ to $\R,$ is bilinear. \break The mapping $L:\mu\mapsto L_\mu $ is a linear isomorphism  from $\ad$ onto $S^\ast$, \break whose inverse is $L^{-1}: \ell \mapsto \mu_\ell $ defined by $\mu_\ell(A):=\ell(\one_A)$ for $A\in \A$.
 \item Let $\Topo$ be a locally convex topology on $S$, and $T$ an allocation space. Then 
\begin{equation*}
T =\ad_\topo \Longleftrightarrow L(T)=(S, \Topo)' .
\end{equation*}
\end{enumerate}
\end{lemma}

\begin{proof} 
\emph{1}.: Bilinearity  is a standard result. This implies that $L$ is linear. To prove that  $L$ is injective, let $\mu \in \ad$ be nonzero. Then $\mu(A)\ne 0$ for some $A \in \A$. Therefore, $L_\mu(\one_A) = \int_\Omega \one_A \dd \mu = \mu(A) \neq 0$, and hence $L_\mu \neq 0$. Thus $L$ is injective. 

To prove that $L$ is surjective, let $\ell \in S^\ast$ and define $\mu_\ell \colon \A \to \R$ by $\mu_\ell (A):=\ell(\one_A)$ for $A\in \A$. Then $\mu_\ell$ is additive. Indeed, let $A,B$ be disjoint sets in $\A$, one has 
\begin{equation*}
\mu_\ell(A \cup B) = \ell(\one_{A\cup B}) = \ell(\one_{A} + \one_{ B}) = \ell(\one_{A}) + \ell(\one_{ B}) = \mu_\ell(A) + \mu_\ell( B)   .
\end{equation*}
This proves that $\mu_\ell \in \ad$. We now show that   $\ell = L_{\mu_\ell }$. Indeed, for any $x:= \sum_{k=1}^K x_k \one_{A_k}\in S$ with $A_k\in \A$ for all $k$, one has  
\begin{equation*}
L_{\mu_\ell}(x) = \int_\Omega x \dd \mu_\ell =  \sum_{k=1}^K x_k \mu_\ell(A_k) = \sum_{k=1}^K x_k  \ell(\one_{A_k}) = \ell(x).
\end{equation*}
Thus $L_{\mu_\ell}=\ell$, proving surjectivity and  $L^{-1}: \ell \mapsto \mu_\ell$ is the inverse of $L$.

\emph{2}.:  By definition of $\ad_\topo$, we have $\ad_\topo = L^{-1}((S, \Topo)')$. Thus the equivalence follows from the fact that $L$ is a linear isomorphism. 
\end{proof}

\subsubsection{Ky Fan's theorem  and the proof of part (a)}

Ky Fan (1968, Theorem 1) established the following result for Hausdorff locally convex spaces. It remains valid without the Hausdorff assumption, and we include the short argument for completeness.

\begin{theorem}\label{kyfan} Let $S$ be a real locally convex vector space, and let $S'$ be its continuous dual.  
Let $\{(x_i, a_i): i \in I\} $ be a family of elements of $S\times \R$. We let $C$ be the   convex cone generated by $(0,0)$ and the family $\{(x_i, a_i): i \in I\} $.

The following conditions are equivalent:

\begin{enumerate}
\item there exists $\ell\in S'$ such that $\ell(x_i)\ge a_i$ for all $i\in I$;
 \item $(0,1) \not\in \overline C$, the closure of $C$. 
\end{enumerate}
\end{theorem}

 We use the following separation theorem (\citet[II, Proposition 4]{Bourbaki1981}) to prove  Ky Fan theorem in the  non-Hausdorff setting. 
 
\begin{theorem} \label{bourbaki}
Let $(E,\Topo)$ be a real locally convex space,    
$C\subseteq E$   be nonempty, closed, convex, and
$K\subseteq E$ be nonempty, compact, convex set such that
$C\cap K=\emptyset$.
Then there exists a continuous linear functional
$f\colon E\to\R$ such that: 
$$\sup\{f(z)\colon z\in K\}
<
\inf\Big\{f(z)\colon z\in C\Big\}.
$$
In particular, this covers the singleton case  $K=\{z_0\}$ whenever $z_0\notin C$.
\end{theorem}

\begin{proof}[Proof of Ky Fan theorem] 
The  necessity part  follows from the continuity and the linearity of the functional $(x,y)\longmapsto \ell(x)-y.$ Conversely, suppose $(0,1)\notin \overline C$. Since $(S , \Topo)$ is a   locally convex  space, the product $E:=S\times \R$ is also locally convex for the product topology $\Topo\times \Topo_\R$ where $\Topo_\R$
is the standard Euclidean topology of $\R$. From Theorem \ref{bourbaki}, we can strictly separate the point $(0,1)$ and the nonempty closed convex set $\overline C\subseteq E$, that is, 
there exist $f:=(\ell,\alpha)\in (S\times\R)'=S'\times \R$, $\alpha\in\R$, and $\gamma\in\R$ such that
$$
\alpha< \gamma:=\inf \Big\{ \ell(x)+\alpha y :(x,y)\in \overline C\Big\}.
$$
Since $\overline C$ is a cone containing $(0,0)$, we have  $\gamma\le0$, hence $\alpha<0$. Moreover, scaling elements of $\overline C$ gives $\gamma=0$, thus
$
\ell(x)+\alpha y\ge0$ for all $(x,y)\in \overline C.
$ 
For every $i\in I, (x_i,a_i) \in \overline C$, hence $ \ell(x_i)+\alpha a_i\ge0$. Thus $-\frac{1}{\alpha} \ell (x_i) \ge a_i$ for all $i\in I$, and $-\frac{1}{\alpha} \ell$ satisfies Condition 1 of the theorem.  
 \end{proof}

\begin{proof}[Proof of Part (a) of Theorem \ref{thm:thm100}] 
It is a consequence of Ky Fan theorem   (Theorem  \ref{kyfan}). Take $S:=S(\Omega, \A)$ and  $C:=C_v$, the convex cone generated  by the family $\{ \big(-\one_\Omega, -v(\Omega)\big), \big(\one_A, v(A)\big): A\in \A' \}\subseteq S\times \R$.

Condition  ($\Topo$-ABA) is equivalent to $(0,1) \notin \overline{C}=\overline{C_v}^\topo$. From Ky Fan theorem it is equivalent to the existence of $\ell\in (S, \Topo)'$ satisfying
 $\ell(-\one_\Omega) \ge -v(\Omega),
\ell(\one_A) \ge v(A)$ for all $  A\in \A',$ and 
  in particular $\ell(\one_\Omega) \ge v(\Omega).$

We now associate with  $ \ell\in (S,\topo)'$,  the   set function $\mu_\ell =L^{-1}(  \ell)$ defined by $\mu_\ell(A) =  \ell (\one_A)$, which belongs to $\ad_\topo $ by Lemma \ref{isomorphismL1}. Then from the above inequalities we deduce that $\mu_\ell \in  \ad_\topo$-$\core(v)\ne \emptyset$.
\end{proof}

\subsubsection{Duality and proof of parts (b) and   (c)}

We now recall the relevant notions of duality. The vector space  $S$ and the allocation space $T$ are in duality, for the canonical bilinear pairing $\langle x, \mu \rangle := \int_\Omega x \dd \mu$, and  $(i)$ $S$ separates  $T$, that is, for every  nonzero $\mu \in T$, there exists $x \in S$ such that $\langle x, \mu \rangle \neq 0$, by Lemma \ref{isomorphismL2} below. We say that it is a weak dual pair, denoted  $\langle S,T\rangle$,  and we can define   the weak topology on $S$, denoted $\sigma(S,T)$,   the Mackey topology on $S$, denoted $\tau(S,T)$,\footnote{$\sigma(S,T)$ on $S$ is the locally convex topology on $S$ generated by the seminorms $p_\mu(x) := |\langle x,\mu \rangle|, \mu \in T$. Equivalently, it is the weakest locally convex topology making every map $L_\mu \colon x \mapsto \langle x,\mu \rangle$, $\mu \in T$, continuous. Thus a net $(x^i)$ converges to $x$ in $\sigma(S,T)$ if and only if $\int_\Omega x^i \dd \mu \longrightarrow \int_\Omega x \dd \mu$ for every $\mu \in T.$  $\tau(S,T)$ is the locally convex topology of uniform convergence on the absolutely convex $\sigma(T,S)$-compact subsets of $T$. It is generated by the seminorms $p_K(x):=\sup_{\mu\in K} |\langle x,\mu \rangle|$, where $K$ ranges over those subsets. Equivalently, $\tau(S,T)$ is the finest locally convex topology on $S$ whose continuous dual is $L(T)$. For general references on  dual pairs we refer to \citet{Bourbaki1981,AliprantisBorder2006}.} and the Mackey--Arens theorem (used in the proof of the theorem) holds true in the setting of weak dual pairs. 

Here, the notion of weak dual pair allows $T$ to fail
to separate $S$, that is, we do not require   that: $(ii)$ for every nonzero $x \in S$, there exists $\mu \in T$ such that $\langle x, \mu \rangle \neq 0$.
The pair $\langle S,T\rangle$ satisfying both separation conditions $(i)$ and $(ii)$ is called dual pair.  
Moreover  $T$ separates $S$  if and
only if $\sigma(S,T)$ and $\tau(S,T)$ are Hausdorff, a requirement that would restrict Part~(b) only to allocation spaces $T$ that separate  $S$. Dropping this requirement and working with weak dual pairs allows us to consider arbitrary allocation spaces.
 
\begin{lemma} \label{isomorphismL2} 
Let $L $ be the isomorphism defined in Lemma \ref{isomorphismL1}, let $\Topo$ be  a locally convex topology on $S$, and  let  $T$  be an  arbitrary allocation space. 

\begin{enumerate}
\item The space $S$ separates  $T$, thus
$\langle S, T\rangle$ is a weak dual pair.

\item  
 $T =\ad_\topo \; \Longleftrightarrow \;
L(T) = (S, \Topo)' \; \Longleftrightarrow \; \sigma(S,T) \subseteq \Topo \subseteq \tau(S,T)   .$

\item
If $\sigma(S,T) \subseteq \Topo \subseteq \tau(S,T)$, the following are equivalent:

\quad $\bullet$ $\Topo$ is Hausdorff;

\quad $\bullet$ $T$  separates  $S$;
 
\item If $\sigma(S,T) \subseteq \Topo \subseteq \tau(S,T)$ and  $T$ contains all the Dirac set functions on $\Omega$, then  $\Topo $  is Hausdorff.
\end{enumerate} 
\end{lemma}

\begin{proof} 
\emph{1}.: It  follows from the bilinearity of the pairing $(x,\mu)\mapsto \int_\Omega x\dd\mu$ and the injectivity of $L$ proved in Lemma \ref{isomorphismL1}. 

\emph{2}.: The first equivalence follows from Lemma \ref{isomorphismL1}.
We now prove the second equivalence. Assume $L(T)=(S, \Topo)^\prime$. Then $L$ is a bijection from $T$ onto  $(S, \Topo)^\prime$ which  means that the locally convex topology $\Topo$ on $S$ is compatible with the weak dual pair $\langle S, T\rangle$, from Part \emph{1}; see \citet[IV, Definition 1, p. 1]{Bourbaki1981}.  From Mackey--Arens theorem, a locally convex topology $\Topo$ on $S$ is compatible with the duality $\langle S, T\rangle$ if and only if $\sigma(S,T)  \subseteq\Topo \subseteq \tau(S,T)  ;$ see \citet[IV, Theorem 1, p. 2]{Bourbaki1981}, a result which holds for  weak dual pairs (and does not need $\Topo$ to be Hausdorff).

\emph{3}.: Assume $\sigma(S,T) \subseteq \Topo \subseteq \tau(S,T)$. 
We now prove   $\Topo$ Hausdorff implies $T$ separates $S$. Let $x\in S$, $x\ne 0$. Since $\{x\}$ is compact and convex, and $\{0\}$ is convex and closed, a standard property of Hausdorff spaces, Theorem~\ref{bourbaki} yields $f\in(S,\Topo)'$ such that $f(x)<f(0)=0.$ But $L(T)=(S,\Topo)'$ by Part 2, hence there exists $\mu\in T$ such that $f=L_\mu$ and one checks that $\int_\Omega x d\mu= L_\mu(x)=f(x)\ne 0$. Thus $(S,\Topo)'$ separates  $S$.

Conversely, assume that $T$ separates $S$. Let $x_0,x_1\in S$ with $x_0\ne x_1$. There exists $\mu\in T$ such that $\langle x_0-x_1, \mu\rangle\ne 0$. Set $f:=L_\mu$, replacing $f$ by $-f$ if necessary, we may assume that $f(x_0)<f(x_1)$. Choose $\alpha\in\R$ such that
$f(x_0)<\alpha<f(x_1).$ The sets $U=\{x\in S\colon f(x)<\alpha\},$  and $V=\{x\in S\colon f(x)>\alpha\}$ are disjoint open neighborhoods of $x_0$ and $x_1$,
respectively. Hence $\Topo$ is Hausdorff.

\emph{4}.: Assume now that the Dirac set functions $\delta_\omega \colon \A \to \R$ are  contained in $T$ for all $\omega \in \Omega$, where $\delta_\omega(A):=\one_A(\omega)$. Let $x\in S, x \neq 0$, then $x(\omega) \neq 0$ for some $\omega \in\Omega$. Hence for $\mu:=\delta_\omega$ one has $\langle x, \mu \rangle = \int_\Omega x \dd \delta_\omega = x(\omega) \neq  0$. Thus $T$ separates   $S$ and  $\Topo$ is Hausdorff by Part 3.
\end{proof}
 
 We now complete the proof of Theorem \ref{thm:thm100}.

\begin{proof}[Proof of   Theorem \ref{thm:thm100}] \ {\it Part (b).} \ By Lemma \ref{isomorphismL2}.1,  $\langle S, T \rangle$ is a weak dual pair, hence the weak and Mackey topologies are well defined. By Lemma \ref{isomorphismL2}.2, $T =\ad_\topo$. Thus the equivalence $[\emph{1} \Longleftrightarrow \emph{2}]$ follows from Part $(a)$.

\noindent
 \ {\it Part (c).} \ The last two assertions of the theorem are direct consequences of Parts \emph{3} and \emph{4} of Lemma \ref{isomorphismL2}.
\end{proof}

\subsection{Applications to specific allocation spaces}\label{sec:subsec26}

\subsubsection{Allocation spaces and compatible topologies}

This section characterizes the nonemptiness of several $T$-cores whose allocation spaces contain all Dirac set functions on $\Omega$. The following lemma lists and ranks the different allocation spaces $T$ that are considered hereafter and it is the key remark to be able to apply Theorem \ref{thm:thm100} to each of these allocation spaces. Several of these spaces have been considered by \citet{Schmeidler1967,Kannai1969,Kannai1992,MarinacciMontrucchio2004,BartlPinter2023,BartlPinter2024,CornetPinter2026}. 

Let $\kappa$ be an infinite cardinal. Following \citet{BartlPinter2024}, 
consider the dual pair $\langle S , \ba^\kappa  \rangle$, where $\ba^\kappa := \ba^\kappa(\Omega,\A)$ denotes the vector space of bounded $\kappa$-additive set functions. Throughout this paper, a net $(A^i)_{i \in I}$ in $\A$ is a $\kappa$-net if $I$ is a directed set with $| I | < \kappa$.\footnote{Here we deviate from \citet{BartlPinter2024}, where a net is a $\kappa$-net if $| I | \leq \kappa$. Thus, $\kappa$ in \citet{BartlPinter2024} corresponds to $\kappa^+$ here.} An additive set function $\mu \in \ad  $ is $\kappa$-additive if it is continuous along every decreasing $\kappa$-net converging to $\emptyset$, that is, if   $A^j \subseteq A^i$ for $i \leq j$ and $\cap_i A^i = \emptyset$, then $\mu (A^i) \to 0$.

\begin{lemma} \label{kappa}
For every infinite cardinal $\kappa$,
\begin{equation*}
\da  \subseteq \cdots \subseteq \ba^{\kappa^+}   \subseteq \ba^\kappa   \subseteq \cdots \subseteq \ba^{\aleph_1}   = \ca \subseteq \ba^{\aleph_0}   = \ba   \subseteq \ad   .
\end{equation*}

\noindent Thus each of the above allocation spaces contains all the Dirac set functions on $\Omega$.
\end{lemma}

The following  Table \ref{tablest} summarizes the correspondence between the choice of the topology $\Topo$  on $S$, the allocation spaces $T = \ad_\Topo=L^{-1}((S,\Topo)')$ of additive set functions, and the core notions. We denote by $\Topo^\ast$ the finest  locally convex vector space topology on $S$, 
which coincides with the Mackey topology $\tau(S,\ad)$.\footnote{By Lemma \ref{isomorphismL1}, the map $L:\ad \to S^\ast$,   where $S^\ast$ is the algebraic dual of $S$,  defined by  
$L_\mu(x)=\int_\Omega x\,d\mu$
is an isomorphism. The finest locally convex topology $\Topo^\ast$ makes every   linear functional $\ell: S\to \R$ continuous: therefore
$(S,\Topo^\ast)'=S^\ast=L(\ad).$
So $\Topo^\ast$ is compatible with the dual pair $\langle S,\ad\rangle$. By the Mackey--Arens theorem, every compatible locally convex topology is no finer than $\tau(S,\ad)$. Hence $\Topo^\ast\subseteq\tau(S,\ad)$. Conversely, $\Topo^\ast$ is the finest locally convex topology of any kind, so it is at least as fine as the locally convex topology $\tau(S,\ad)$. Therefore
 $\Topo^\ast=\tau(S,\ad).$} Finally,  the sup-norm topology, denoted  $\Topo_{\|\cdot\|_{\infty}}$, coincides with the Mackey topology $\tau(S,\ba)$.\footnote{The continuous dual of $(S,\|\cdot\|_\infty)$ can be  identified with $\ba$ through
the isomorphism $L: \ad \to S^\ast$ in Lemma \ref{isomorphismL1}. The sup-norm topology is therefore compatible with the dual pair $\langle S,\ba\rangle$. Moreover, the norm topology of every normed space is its Mackey topology. Consequently, $\tau(S,\ba)$ is the topology induced by $\|\cdot\|_\infty.$ Completeness of $S$ is not needed for this fact.}
 
\begin{table}[htbp]
\centering
\begin{tabular}{lll}
\hline
Locally convex topology $\Topo$ on $S$
  & Allocation space & Core notion \\
\hline
$\sigma(S,\ad)\subseteq\Topo\subseteq\tau(S,\ad)=\Topo^\ast$
  & $\ad$ & $\ad$-core \\[4pt]
$\sigma(S,\ba)\subseteq\Topo\subseteq\tau(S,\ba)=\Topo_{\|\cdot\|_\infty}$
  & $\ba$ & $\ba$-core \\[4pt]
$\sigma(S,\ca)\subseteq\Topo\subseteq\tau(S,\ca)$
  & $\ca$ & $\ca$-core \\[4pt]
$\sigma(S,\ba^\kappa)\subseteq\Topo
 \subseteq\tau(S,\ba^\kappa)$
  & $\ba^\kappa$ & $\ba^\kappa$-core \\[4pt]
$\sigma(S,\da)\subseteq\Topo\subseteq\tau(S,\da)$
  & $\da$ & $\da$-core \\
\hline
\end{tabular}
\caption{Compatible topologies, allocation spaces,
and core notions.}
\label{tablest}
\end{table}

\begin{proof}[Proof of Lemma \ref{kappa}] 
All the inclusions and equalities are straightforward except the first inclusion, which we prove below.
 Let $\mu\in\da$, then for some $m\in \N$, 
$\mu=\sum_{j=1}^m a_j \delta_{\omega_j},$ for $a_j\in\R,\  \omega_j\in\Omega.$
This is a bounded additive set function, since
$|\mu(A)| \leq \sum_{j=1}^m |a_j|, $  for all $A \in \A .$

Let $(A^i)_{i\in I}$ be a decreasing net in $\A$ such that $|I|<\kappa$ and $\bigcap_{i \in I} A^i = \emptyset$. For each $j=1,\dots,m$, choose $i_j\in I$ such that $\omega_j \notin A^{i_j}$. Since $I$ is directed and the set of indices $i_1,\dots,i_m$ is finite, there is $i_0\in I$ with $i_j\leq i_0$ for every $j$. For every $i \geq i_0$, the decreasing property gives $A^i\subseteq A^{i_j}$ for each $j$, so $\omega_j\notin A^i$ for all $j$. Therefore,
$\mu(A^i) = \sum_{j=1}^m a_j \delta_{\omega_j}(A^i) = 0 $ for all $i \geq i_0.$
Hence $\mu(A^i) \to 0$, and thus $\mu \in \ba^{\kappa}$.
\end{proof}

\subsubsection{The \citet{BartlPinter2024} $\ba^\kappa$-core and related cores}

The next corollary applies to every allocation space $T$ with
$\da \subseteq T \subseteq \ad$. For $T=\ba^{\lambda^+}$, where $\lambda$ is an
infinite cardinal, including $\ca=\ba^{\aleph_1}$, it recovers the
characterization of \citet{BartlPinter2024} for their index $\lambda$. It also
covers $\ba^\kappa$ for limit cardinals $\kappa$, including
$\ba=\ba^{\aleph_0}$, and the $\da$-core. The $\ba$- and $\ad$-cores, for which
the compatible topologies can be described explicitly, are treated separately
in Corollaries~\ref{thm:thm22} and~\ref{thm:thm20}.

\begin{corollary}\label{cor:corca} 
Let $v \in \mathcal{G}{(\Omega,\A')}$, let $T$ be an allocation space satisfying $\da\subseteq T \subseteq \ad$, and  let $S$  be endowed with a  locally convex  topology $\Topo$ such that  $\sigma(S,T)\subseteq \Topo \subseteq \tau(S,T)$.
Then the following are equivalent: 

\begin{enumerate}
\item  ($\Topo$-ABA):\ \ $v$ is $\Topo$-asymptotically balanced;  

\item $\emptyset \neq T\text{-}\core (v) = \bigl\{\mu \in T  \colon \mu(A) \geq v(A)\, \forall A \in \A', \ \mu(\Omega) = v(\Omega)\bigr\}$.
\end{enumerate}
Moreover the chosen topology $ \Topo$ is Hausdorff. 
\end{corollary}

\begin{proof} 
By Lemma \ref{kappa}, the allocation space $T$ contains all the Dirac set functions on $\Omega$. Thus the corollary is a direct consequence of Theorem~\ref{thm:thm100}.
\end{proof}

\subsubsection{The additive and bounded additive core}

  We now consider two cases in which the Mackey topology
can be identified explicitly. For $T=\ad$, which we introduce in this paper, the Mackey topology $\tau(S,\ad)$
coincides with the finest locally convex topology
$\Topo^*$ on $S$. For $T=\ba$, the Mackey topology $\tau(S,\ba)$
coincides with the topology $\Topo_{\|\cdot\|_\infty}$
induced by the sup norm on $S$. These identifications provide concrete formulations of
the corresponding core characterizations. The following two Corollaries \ref{thm:thm20} and \ref{thm:thm22}  are thus direct consequences of our main result
 Theorem~\ref{thm:thm100}.

\begin{corollary}\label{thm:thm20}
Let $v \in \mathcal{G}{(\Omega,\A')}$, let  $\Topo^\ast$ be the finest (greatest) locally convex  topology on $S:=S (\Omega,\A)$, and let $S$  be endowed with a  locally convex  topology $\Topo$  such that 
$\sigma(S,\ad) \subseteq \Topo\subseteq \Topo^\ast$. Then the following  conditions are equivalent: 
 
\begin{enumerate}
\item $\big(\Topo$-ABA$\big):\ \  v$ is $\Topo$-asymptotically balanced; 

\item $\emptyset \neq \ad$-$\core (v) = \bigl\{ \mu \in \ad  \colon  \mu(A) \geq v(A), \ \forall A \in \A',\ \mu(\Omega) = v(\Omega)\bigr\}$.
\end{enumerate}
Moreover the chosen topology $ \Topo$ is Hausdorff. 
\end{corollary}

The next result characterizes the nonemptiness of the $\ba$-core for games
with restricted or unrestricted cooperation. The question goes back to
\citet{Schmeidler1967}, who studied nonnegative games; \citet{Kannai1992}
gave an alternative proof using the results of \citet{KyFan1968} on systems of
linear inequalities. See also \citet{MarinacciMontrucchio2004} for games with
unrestricted cooperation. \citet{BartlPinter2023} treat games that are bounded
below, with both unrestricted and restricted cooperation.
\citet{BartlPinter2024} characterize the nonemptiness of the
$\kappa$-additive core of arbitrary games for every infinite cardinal $\kappa$
in their indexing, the smallest case being the countably additive core. Their
duality argument also applies to $\ba$, and
Corollary~\ref{thm:thm22} can be viewed as the $\ba$ counterpart of their
theorem. It requires no lower bound on the game.

\begin{corollary}\label{thm:thm22}
Let $v \in \mathcal{G}{(\Omega,\A')}$  and let $S$  be endowed with a  locally convex  topology $\Topo$  such that  $\sigma(S,\ba)\subseteq \Topo \subseteq \Topo_{\|\cdot\|_{\infty}}$. The following are equivalent: 
 
\begin{enumerate}
\item ($\Topo$-ABA): \ \ $v$ is   $ \Topo$-asymptotically balanced; 

\item $\emptyset \neq \ba\text{-}\core (v) = \bigl\{\mu \in \ba   \colon \mu(A) \geq v(A)\, \forall A \in \A', \ \mu(\Omega) = v(\Omega)\bigr\}$.
\end{enumerate}
Moreover the chosen topology $ \Topo$ is Hausdorff. 
\end{corollary}

\subsubsection{The Bondareva--Shapley--Faigle theorem}

We now recover the Bondareva--Shapley
theorem \citep{Bondareva1963,Shapley1967}, extended by \citet{Faigle1989} to games with
restricted cooperation. 

\begin{corollary}\label{thm:thm19}
Let $v \in \mathcal{G}{(\Omega,\A')}$, and assume that $\A'$ is finite. Then the following conditions are equivalent:

\begin{enumerate}
\item $(BA)$: \  $v$ is  balanced;

\item $\emptyset \neq \ad\text{-}\core (v) = \bigl\{ \mu \in \ad  \colon \mu(A) \geq v(A),\, \forall A \in \A',\, \mu(\Omega) = v(\Omega)\bigr\}$.
\end{enumerate}
\end{corollary}

\begin{proof} 
Let $S$ be endowed with the finest (greatest) locally convex vector space topology $\Topo^\ast$. By Corollary \ref{thm:thm20}, $\ad\text{-}\core (v) \neq \emptyset$ if and only if $v$ is $\Topo^\ast$-asymptotically balanced. Since $\ad$ contains every Dirac set function and $\Topo^\ast$ is finer than $\sigma(S,\ad)$, the topology $\Topo^\ast$ is Hausdorff. As $\A'$ is finite, Part 2 of Proposition~\ref{prop:variousABA} shows that $\Topo^\ast$-asymptotic balancedness is equivalent to balancedness.
\end{proof}

\section{Core nonemptiness under unrestricted cooperation}

In this subsection, we consider games with unrestricted cooperation, that is, when $\A'$ is a field, a case which differs significantly from the general case as pointed out by \citet{BartlPinter2023}.

\subsection{The additive core}\label{sec:subsec27}

\subsubsection{Balancedness and the additive core}

First we consider the additive core. In the unrestricted-cooperation case the following result is new and provides a stronger conclusion than Corollary \ref{thm:thm20} for  additive cores.  Balancedness alone guarantees its nonemptiness.

\begin{theorem}\label{thm:thm21}
Let $v \in \mathcal{G}(\Omega,\A)$ be  a game with unrestricted cooperation, that is, $\A$ is a field. Then the following  conditions are equivalent:

\begin{enumerate}
\item (BA): \ $v$ is  balanced;

\item $\emptyset \neq \ad\text{-}\core (v) :=\bigl\{ \mu \in \ad  \colon \mu(A) \geq v(A),\, \forall A \in \A, \mu(\Omega) = v(\Omega)\bigr\}$.
\end{enumerate}
\end{theorem}

\begin{proof} 
\emph{1}. $\Longrightarrow$ \emph{2}.: Assume that $v$ is balanced. For each $A \in \A$, let

\begin{equation*}
I_A = [v(A),\,v(\Omega)-v(A^\complement)], \mspace{40mu} \mathcal{K} = \prod_{A \in \A} I_A   .
\end{equation*}

Balancedness, applied to the family $\{A,A^\complement\}$ with both weights equal to $1$, gives $v(A) + v(A^\complement) \leq v(\Omega)$. Therefore, each $I_A$ is nonempty and compact, hence $\mathcal K$ is nonempty and compact by Tychonoff theorem.

Let $\mathfrak{F} = \{ \mathcal{F} \subseteq \A \colon  | \mathcal{F} | < \infty, \ \mathcal{F} \text{ is a field}\}$. For every  $\mathcal{F} \in \mathfrak{F}$, let $\ad(\Omega,\mathcal{F})$ be the space of all additive set functions on the finite field $\mathcal F$ and 
\begin{equation*}
\core_{\mathcal F} (v) = \ad\text{-}\core(v|_{\mathcal{F}}), \mspace{30mu} \mathcal C_{\mathcal{F}} = \{\mu \in \mathcal{K} \colon \mu|_{\mathcal{F}} \in \core_{\mathcal{F}}(v)\}   .
\end{equation*}
Then it is clear that the sets $\mathcal C_{\mathcal{F}}$, $\mathcal{F} \in \mathfrak{F}$, are closed subsets of $\mathcal K$. 
 
Moreover, $\mathcal{C}_{\mathcal{F}}$ is nonempty for every $\mathcal{F}\in\mathfrak{F}$. Indeed, $v|_{\mathcal{F}}$ is balanced, since every balanced family of coalitions in $\mathcal{F}$ is also a balanced family in $\A$. By the Bondareva--Shapley Theorem (Corollary~\ref{thm:thm19}), there exists $\mu_{\mathcal{F}} \in \core_{\mathcal{F}}(v|_{\mathcal{F}})$. For every $A\in\mathcal{F}$, coalitional rationality and efficiency give
\begin{equation*}
v(A)\leq \mu_{\mathcal{F}}(A) = v(\Omega)-\mu_{\mathcal{F}}(A^\complement) \leq v(\Omega) - v(A^\complement)   .
\end{equation*}
Hence $\mu_{\mathcal{F}}(A)\in I_A$ for every $A\in\mathcal{F}$. For each $A \in \A \setminus \mathcal{F}$, choose any $x_A \in I_A$, and define $\tilde{\mu} \in \mathcal{K}$ by

\begin{equation*}
\tilde{\mu}(A) =
\begin{cases}
\mu_{\mathcal{F}}(A), & A \in \mathcal{F},\\
x_A, & A \notin \mathcal{F} .
\end{cases}
\end{equation*}

Then $\tilde{\mu}|_{\mathcal{F}} = \mu_{\mathcal{F}}$, so $\tilde{\mu} \in \mathcal{C}_{\mathcal{F}}$. Thus $\mathcal{C}_{\mathcal{F}} \neq \emptyset$.

The family $(\mathcal{C}_{\mathcal{F}})_{\mathcal{F} \in \mathfrak{F}}$ has the finite intersection property. Indeed, let $\mathcal{F}_1,\ldots,\mathcal{F}_n \in \mathfrak{F}$. There exists $\mathcal{F} \in \mathfrak{F}$ containing $\mathcal{F}_1 \cup \cdots \cup \mathcal{F}_n$; for example, take the finite field generated by this union. If $\widetilde{\mu} \in \mathcal{C}_{\mathcal{F}}$, then $\widetilde{\mu}|_{\mathcal{F}_j} \in \core_{\mathcal{F}_j}(v|_{\mathcal{F}_j})$ for each $j=1,\ldots,n$. Therefore, $\mathcal{C}_{\mathcal{F}} \subseteq \bigcap_{j=1}^{n}\mathcal{C}_{\mathcal{F}_j},$ so every finite intersection of these sets is nonempty. Since the sets $\mathcal{C}_{\mathcal{F}}$ are closed in the compact space $\mathcal{K}$, the finite intersection property implies that $\bigcap_{\mathcal{F} \in \mathfrak{F}} \mathcal{C}_{\mathcal{F}} \neq \emptyset$.

Let $\mu \in \bigcap_{\mathcal{F} \in \mathfrak{F}} \mathcal C_{\mathcal{F}}$. Then $\mu \in \ad (\Omega,\A)$. Indeed,  take disjoint $A,B\in\mathcal A$, and let $\mathcal F$ be the finite field generated by $A$ and $B$. Since $\mu\in\mathcal C_{\mathcal F}$, its restriction to $\mathcal F$ belongs to $\core_{\mathcal F}(v|_{\mathcal F})$, and is therefore additive. Hence $\mu(A\cup B)=\mu(A)+\mu(B)$. Thus $\mu\in\ad(\Omega,\mathcal A)$. 

Moreover, for each $A \in \A$ it holds that $\mu(A) \geq v(A)$, since there exists $\mathcal{F} \in \mathfrak{F}$ such that $A \in \mathcal{F}$, and $\mu \in \mathcal{C}_{\mathcal{F}}$. Similarly, $\mu(\Omega) = v(\Omega)$. Therefore, $\mu \in \ad\text{-}\core (v)$.

\emph{2}. $\Longrightarrow$ \emph{1}.: Let $\mu \in \ad\text{-}\core(v)$. Then for every balanced family $(A_k,\theta_k)_{k=1}^K$, that is, $K \in \N^\ast$, $\theta_k \geq 0$, $A_k \in \A$, $k=1,\ldots,K$, and $\sum_{k=1}^K \theta_k \one_{A_k} = \one_\Omega$, it holds that $\sum_{k=1}^K \theta_k v(A_k) \leq \sum_{k=1}^K \theta_k \mu(A_k) = \mu(\Omega) = v(\Omega)$.
\end{proof}

\subsubsection{Why unrestricted cooperation matters}

The following Example \ref{example:algebraiccore} shows that Theorem \ref{thm:thm21} may not hold if the game $v$ has restricted cooperation.
  
\begin{example}\label{example:algebraiccore}
Let $\Omega = \N=\{0,1,2, \hdots\}$, $C = \{1\}$, $D = \{0\} \cup \{n \colon n \geq 2\}$,   

 $A_n = \{0,n+2\}$, $B_n = \{n+2\}$, $D_n = D \setminus B_n$, $n \in \N^\ast$,  

$\A' = \{\emptyset,\Omega,C, D\} \cup \{A_n, B_n,D_n \colon n \in \N^*\}$,  

 $v(\emptyset) = v(\Omega) = v(C) = v(D) = 0$, 
 
 $v(A_n) = n$, $v(B_n) = v(D_n) = 0$, $n \in \N^\ast$.
 \smallskip
 
Clearly, $\A'$ is not a field. We now show that $v$ is balanced. Consider a finite balanced family of feasible coalitions with nonnegative weights. After removing the coalitions with zero weight (and aggregating weights if a coalition occurs more than once), we may write this family as a finite set $\mathcal{B}\subseteq\A'$ with weights $\theta_S>0$ for $S\in\mathcal{B}$, satisfying $\sum_{S\in\mathcal{B}}\theta_S\one_S = \one_\Omega$. For notational convenience, set $\theta_S=0$ for $S\in\A'\setminus\mathcal{B}$. Let
\begin{equation*}
F = \{n \in \mathbb{N}^\ast \colon A_n \in \mathcal{B} \text{ or }B_n\in\mathcal{B} \text{ or }D_n\in\mathcal{B}\}.
\end{equation*}
Evaluating the balancedness identity at player $0$ gives
\begin{equation}\label{eq:eq0}
1=\theta_\Omega+\theta_D
+\sum_{n\in F}\theta_{A_n}
+\sum_{n\in F}\theta_{D_n}.
\end{equation}
Since $F$ is finite, choose $m\in\mathbb{N}^\ast\setminus F$.
Evaluating the identity at player $m+2$ gives
\begin{equation}\label{eq:eqm+2}
1=\theta_\Omega+\theta_D+\sum_{n\in F}\theta_{D_n}.
\end{equation}
Indeed, $\Omega$ and $D$ contain $m+2$, and each $D_n$ with $n\in F$ contains $m+2$ because $n\ne m$. None of the coalitions $A_n$ or $B_n$ with $n\in F$ contains $m+2$.

Subtracting \eqref{eq:eqm+2} from \eqref{eq:eq0} yields $\sum_{n \in F} \theta_{A_n} = 0$. Since the weights are nonnegative, $\theta_{A_n}=0$ for every $n \in F$. The coalitions $A_n$ are the only feasible coalitions with nonzero value. Therefore, $\sum_{S \in \mathcal{B}} \theta_S v(S) = 0 = v(\Omega)$, which proves that $v$ is balanced.

Next we show that $\ad\text{-}\core (v) = \emptyset$. Suppose for contradiction that there exists $\mu \in \ad\text{-}\core(v)$. Since $C$ and $D$ form a partition of $\Omega$, efficiency and coalitional rationality imply $\mu(C) = \mu(D)=0$. Similarly, for every $n$, $B_n$ and $D_n$ form a partition of $D$. Then by coalitional rationality $\mu(B_n)\geq 0$ and $\mu(D_n) \geq 0$, while additivity gives $\mu(B_n) + \mu(D_n) = \mu(D) = 0$. Therefore, $\mu(B_n) = \mu(D_n) = 0$, for all $n$. 

Since $A_n=\{0\}\cup B_n$ is a disjoint union and $\{0\} = A_n\setminus B_n\in\A$, additivity and $\mu(B_n) = 0$ give $\mu(A_n) = \mu(\{0\}) + \mu(B_n) = \mu(\{0\})$ for every  $n \in \mathbb{N}^\ast$. Choose $n \in \mathbb{N}^\ast$ such that $n > \mu(\{0\})$. Then $\mu(A_n) = \mu(\{0\}) < n = v(A_n)$, contradicting coalitional rationality. 
\end{example}

\subsection{The bounded additive core of bounded-below games}\label{sec:subsec28}

\subsubsection{Equality of the additive and bounded additive cores}
The following theorem recovers the unrestricted-cooperation case of the balancedness characterization of the $\ba$-core established by \citet{BartlPinter2023}. An alternative proof, using methods from mathematical finance, is given in \citet{CornetPinter2026}. The theorem below also shows that, for bounded-below games without restricted cooperation,
the $\ad$-core coincides with the $\ba$-core.
 
\begin{theorem}\label{cor:thm1}
Let $v \in \mathcal{G}{(\Omega,\A)}$ be  a game without restricted cooperation, that is, $\A$ is a field, and assume that $v$ is bounded below. Then  
\begin{description}
\item[(a)] $\ba\text{-}\core(v) = \ad\text{-}\core (v)$.

\item[(b)] The following two conditions are equivalent:

\begin{enumerate}
\item (BA): \ $v$ is balanced;

\item $\ba\text{-}\core (v) \neq \emptyset$.
\end{enumerate}
\end{description}
\end{theorem}

\begin{proof}
\textbf{(a)}: First, we have  $\ba\text{-}\core(v) \subseteq \ad\text{-}\core (v)$ since $\ba\subseteq \ad$. Conversely, let $\mu \in\ad\text{-}\core (v)$, that is, $\mu \in \ad$, $\mu(A) \geq v(A)$, for all $A \in \A$, and $\mu(\Omega) = v(\Omega)$. Since $v$ is bounded below there exists $M \geq 0$ such that $v(A) \geq -M$, for all $A \in \A$. Therefore, $ \mu(A) \geq v(A) \geq -M$ and $v(\Omega) - \mu(A) = \mu(\Omega) - \mu(A) = \mu(A^\complement) \geq v(A^\complement) \geq -M$. Thus $v(\Omega) + M \geq \mu(A) \geq -M$, for all $A \in \A$. Thus $\mu$ is bounded on $\A$, and hence belongs to $\ba$ and also to $\ba\text{-}\core(v)$.

\bigskip

\textbf{(b)}:  Since $\A$ is a field, by Theorem \ref{thm:thm21} , the game  $v$ is balanced if and only if $\ad\text{-}\core (v) \neq \emptyset$. By Part \textbf{(a)} $\ba\text{-}\core(v) = \ad\text{-}\core (v)$, therefore, $\ba\text{-}\core(v) \neq \emptyset$ if and only if  $v$ is balanced.
\end{proof}

\subsubsection{Balancedness and sup-norm asymptotic balancedness}

The following proposition  states that balancedness and $\Topo_{\|\cdot\|_{\infty}}$-asymptotic balancedness are equivalent for bounded-below games without restricted cooperation. 

\begin{proposition}\label{equiv-BA-ABA} Let
$v \in \mathcal{G}{(\Omega,\A)}$ be a game without restricted cooperation, that is, $\A$ is a field, and assume that $v$ is bounded below. Then the following conditions    are equivalent:

\begin{enumerate}
\item (BA): \ $v$ is balanced;

\item ($\Topo_{\|\cdot\|_{\infty}}$-ABA): \ $v$ is $\Topo_{\|\cdot\|_{\infty}}$-asymptotically balanced.
\end{enumerate}
\end{proposition}

The result follows immediately from Theorem \(\ref{cor:thm1}\) and Corollary \(\ref{thm:thm22}\). We nevertheless give an alternative proof, which may be of independent interest because it does not rely on the nonemptiness of the \(\ba\)-core (as in Corollary \(\ref{thm:thm22}\)) or the \(\ad\)-core (as in the proof of Theorem \(\ref{cor:thm1}\)).

\begin{proof}  
\emph{2}. $\Longrightarrow$ \emph{1}.: This follows from Proposition $\ref{prop:variousABA}$.

\emph{1}. $\Longrightarrow$ \emph{2}.:  Take a bounded-below game without restricted cooperation $v \colon \A\to \R$, that is, $\A$ is a field, and for some $M \geq 0$, $v(A) \geq -M$, for all $A \in \A$. Suppose that $v$ is balanced. We first show that  
\begin{equation}\label{eq:eqbal}
y \leq \bigl(2M + v(\Omega) \bigr) \|x\|_{\infty}\quad \text{ for every }(x,y) \in C_v.
\end{equation}
Take $(x,y) \in C_v$, and set $\varepsilon=\|x\|_{\infty}$. The range of the simple function $x$ is ordered as $x_1 > \ldots > x_K$, where $K$ is the cardinality of the range of $x$.  Then $\varepsilon - x_1 < \ldots < \varepsilon - x_K$ and

\begin{equation*}
\varepsilon \one_\Omega-x=\sum_{k=1}^K\theta_k\one_{A_k}   ,
\end{equation*}
\noindent 
where 
 $\theta_1 = \varepsilon - x_1 \ge 0$, $A_1 = \Omega$, $\theta_k = x_{k-1} - x_k > 0$,  

$A_k = \{ \o \in \O \colon x(\o) \leq x_k \} = \{ \o \in \O \colon \varepsilon - x(\o) \geq \varepsilon - x_k \}$, $k = 2,\ldots,K$,

\noindent
and the sets  $A_k$ are feasible since the game $v$ has unrestricted cooperation.

Moreover,
\begin{equation*}
\sum_{k=1}^K \theta_k = \varepsilon - x_K \leq \varepsilon + |x_K| \leq 2 \varepsilon   .
\end{equation*}
Since $C_v$ is a convex cone,   $(x,y)\in C_v$, $(-\varepsilon\one_\Omega,-\varepsilon v(\Omega))\in C_v$, \break and $ (\varepsilon \one_\Omega-x,\sum_{k=1}^K\theta_k v(A_k)) \in C_v$, the sum of these three elements also belongs to the convex cone $C_v$, that is 
\begin{equation*}
\Big(0, y - \varepsilon v(\Omega) + \sum_{k=1}^K \theta_k v(A_k) \Big) \in C_v   .
\end{equation*}
By (BA) and Lemma \ref{lemma1}, we get 
\begin{equation*}
y - \varepsilon v(\Omega) + \sum_{k=1}^K\theta_k v(A_k) \leq 0   .
\end{equation*}
Therefore, 
\begin{equation*}
y \leq \varepsilon v(\Omega) + M \sum_{k=1}^K\theta_k \leq \varepsilon \bigl(v(\Omega)+2M\bigr)   ,
\end{equation*}
\noindent which proves \eqref{eq:eqbal}.

Now let $(0,y) \in \overline{C_v}^{\topo_{\|\cdot\|_\infty}}$. Take a net $(x^i,y^i)_{i\in I}$ in $C_v$ such that $(x^i,y^i) \to (0,y)$. Then by \eqref{eq:eqbal} we get
\begin{equation*}
y = \lim_i y^i \leq \lim_i \bigl(2M + v(\Omega) \bigr) \| x^i \|_{\infty} = 0   .
\end{equation*}
Thus $y \leq 0$, which proves ($\Topo_{\|\cdot\|_{\infty}}$-ABA). 
\end{proof}

 We end with a remark.
 
\begin{remark}
\citet[Example 5]{BartlPinter2023} provide an example of a
balanced game that is bounded above but not bounded below
and whose $\ba$-core is empty. Thus, the assumption that
the game is bounded below cannot be dropped from
Proposition~\ref{equiv-BA-ABA} or Theorem~\ref{cor:thm1}.

Moreover, a slight modification of the game in
\citet[Example 7]{BartlPinter2023}, with the value of the
grand coalition set to $2$, provides an example of a
nonnegative bounded balanced game with restricted
cooperation whose $\ba$-core is empty.
Let $\Omega=\N^\ast$ and let
$
\A'=\{\emptyset,\Omega,\Omega\setminus\{1\},\{1\}\}
\cup\{\{1,n\}:n\geq2\}.
$
Define
$
v(\Omega)=v(\{1\})=2, 
v(\{1,n\})=2+\frac{1}{n}\quad(n\geq2),$
and set $v(\emptyset)=v(\Omega\setminus\{1\})=0$.
The field $\A$ generated by $\A'$ is the finite-cofinite
field on $\Omega$. Define $\mu\in\ad$ by
$\mu(\Omega)=2$, $\mu(\{1\})=2$, and
$\mu(\{n\})=1/n$ for $n\geq2$, extending $\mu$ to finite
sets by additivity and to cofinite sets by
$\mu(A)=2-\mu(A^\complement)$.
One easily checks that $\mu\in\ad\text{-}\core(v)$.
Consequently, the $\ad$-core is nonempty and the game
is balanced.
On the other hand, every $\nu\in\ad\text{-}\core(v)$
must satisfy $\nu(\{1\})=2$, by efficiency and coalitional
rationality, and $\nu(\{n\})\geq1/n$ for every $n\geq2$.
Hence
$
\nu(\{1,\ldots,n\})\geq2+\sum_{k=2}^n\frac{1}{k}
\longrightarrow+\infty.
$
Thus $\nu\notin\ba$, proving that the $\ba$-core is empty.

This example shows that neither Theorem~\ref{cor:thm1}
nor Proposition~\ref{equiv-BA-ABA} extends to arbitrary
games with restricted cooperation, even when the game
is bounded and nonnegative.
\end{remark}
 
\section{Conclusion}\label{sec:sec3}

This paper studies balancedness, asymptotic balancedness,
and core  non\-emptiness in transferable utility games with
possibly infinitely many players, including games with
restricted cooperation, in which only a specified class
of coalitions is feasible. We extend the notion of
balancedness to arbitrary player sets and formulate
asymptotic balancedness relative to a locally convex
topology $\Topo$ on the space $S$ of simple measurable
functions.

Our main theorem shows that, for any allocation space
$T$ and any locally convex topology $\Topo$
satisfying $\sigma(S,T)\subseteq\Topo\subseteq\tau(S,T),$ 
the $T$-core is nonempty if and only if the game is
$\Topo$-asymptotically balanced.
The result does not require $\Topo$ to be Hausdorff or,
equivalently, $T$ to separate the points of $S$.
This allows us to treat Hausdorff and non-Hausdorff
topologies within a unified framework.

Applying the theorem yields characterizations of the
nonemptiness of the $\da$-, $\ba^\kappa$-, $\ca$-,
$\ba$-, and $\ad$-cores. Each locally convex topology
$\Topo$ on $S$ determines an associated allocation space
$\ad_\Topo$, namely its continuous dual. If $\Topo_1\subseteq\Topo_2$, then
$\ad_{\Topo_1}\subseteq\ad_{\Topo_2}$.
Moreover, topologies with the same continuous dual yield
equivalent asymptotic balancedness conditions.

The relationship between balancedness and asymptotic
balancedness depends on the cooperation structure and
the topology. If the class of feasible coalitions
$\A'$ is finite and $\Topo$ is Hausdorff, the two
conditions coincide. When $\A'$ is infinite, they may
differ even if $\Topo$ is Hausdorff. They may also differ
when $\A'$ is finite if $\Topo$ is not Hausdorff.
Under restricted cooperation, a balanced and bounded
game may have an empty $\ba$-core.

For games without restricted cooperation, balancedness
characterizes the nonemptiness of the $\ad$-core,
without any boundedness assumption. If the game is
bounded below, its $\ad$-core and $\ba$-core coincide.
Consequently, balancedness is then equivalent  both to
 nonemptiness of the $\ba$-core and asymptotic
balancedness with respect to the sup-norm topology.

The following tables summarize the correspondence
between locally convex topologies on $S$ and allocation
spaces $T\subseteq\ad$, together with their main
properties.

\begin{table}[h!]
\begin{center}
\begin{tabular}{p{0.38\linewidth} c p{0.52\linewidth}}
\hline
\textbf{Given} & & \textbf{Associated object} \\
\hline
A locally convex topology $\Topo$
  & $\longrightarrow$ &
  The allocation space\\
  &&
  $\ad_\Topo=L^{-1}\big((S,\Topo)'\big)$
  \\[6pt]
An allocation space $T$
  & $\longrightarrow$ &
  Any locally convex topology $\Topo_T$ satisfying
  $\sigma(S,T)\subseteq\Topo_T\subseteq\tau(S,T)$
  \\
\hline
\end{tabular}
\end{center}
\caption{The logical directions}\label{table1}
\end{table}

Here, $\Topo_T$ denotes any locally convex topology
compatible with the pairing between $S$ and $T$.

\begin{table}[h!]
\begin{center}
\begin{tabular}{p{0.40\linewidth} c p{0.52\linewidth}}
\hline
\textbf{Property} & &
\textbf{Equivalent condition or consequence} \\
\hline
$v$ $\Topo$-asymptotically balanced
  & $\iff$ & $\ad_\Topo$-$\core(v)\ne\emptyset$
  \\[3pt]
$v$ $\Topo_T$-asymptotically balanced
  & $\iff$ & $T$-$\core(v)\ne\emptyset$
  \\[4pt]
$\Topo_1\subseteq\Topo_2$
  & $\implies$ & $\ad_{\Topo_1}\subseteq\ad_{\Topo_2}$
  \\[4pt]
$\Topo_1,\Topo_2$ are compatible with  
  & $\iff$ & $\ad_{\Topo_1}=\ad_{\Topo_2}$
  \\[4pt] 
  the same allocation space &   &  
  \\[4pt]
$\Topo_T$   Hausdorff
  & $\iff$ & $T$ separates the points of $S$
  \\[4pt]
The compatible topology for $T$ is unique
  & $\iff$ & $\sigma(S,T)=\tau(S,T)$
  \\[4pt]
The compatible topology for $T$ is unique
  & $\Longleftarrow$ & $\dim T<\infty$
  \\
\hline
\end{tabular}
\end{center}
\caption{The results}\label{table2}
\end{table}

\end{document}